\documentclass[journal,10pt]{IEEEtran}

\usepackage{amsmath,amssymb,amsfonts}
\usepackage{algorithmic}
\usepackage{graphicx}
\usepackage{textcomp}
\usepackage{xcolor}
\usepackage{cite}
\usepackage{url}
\usepackage{booktabs}
\usepackage{multirow}
\usepackage{array}
\usepackage{algorithm}
\usepackage{subcaption}

\def\BibTeX{{\rm B\kern-.05em{\sc i\kern-.025em b}\kern-.08em
    T\kern-.1667em\lower.7ex\hbox{E}\kern-.125emX}}

\newcommand{\xvec}{\mathbf{x}}
\newcommand{\zvec}{\mathbf{z}}

\newcommand{\pvec}{\mathbf{p}}
\newcommand{\mvec}{\mathbf{m}}
\newcommand{\yvec}{\mathbf{y}}
\newcommand{\Real}{\mathbb{R}}

\newcommand{\mean}{\operatorname{mean}}
\newcommand{\sd}{\operatorname{sd}}

\makeatletter
\renewcommand{\normalsize}{%
  \@setfontsize\normalsize\@xpt\@xipt      
  \abovedisplayskip 8\p@ \@plus2\p@ \@minus4\p@
  \abovedisplayshortskip \z@ \@plus2\p@
  \belowdisplayshortskip 4\p@ \@plus2\p@ \@minus2\p@
  \belowdisplayskip \abovedisplayskip
  \let\@listi\@listI
}
\makeatother

\begin{document}

\title{\fontsize{17}{20}\selectfont Synesthesia of Machines (SoM)-Based Temporal-Adaptive Transmission for Real-Time Perceptual Data Streams}

\author{
  Xinwei~Chen,
  Haozhen~Li,~\IEEEmembership{Graduate~Student~Member,~IEEE},
  Rongqing~Zhang,~\IEEEmembership{Senior~Member,~IEEE},
  and~Xiang~Cheng,~\IEEEmembership{Fellow,~IEEE}%
  \thanks{Manuscript received xxxx. (Corresponding author: Xiang Cheng.)}%
  \thanks{Xinwei Chen is with Xi'an Jiaotong University, Xi'an 710049, China (email: chenxinwei0@stu.xjtu.edu.cn).}%
  \thanks{Haozhen Li and Xiang Cheng are with the State Key Laboratory of Photonics and Communications, School of Electronics, Peking University, Beijing 100871, China (email: \{pkuimlhz, xiangcheng\}@pku.edu.cn).}%
  \thanks{Rongqing Zhang is with the Intelligent Transportation Thrust, The Hong Kong University of Science and Technology (Guangzhou), Guangzhou 511453, China (email: rongqingz@hkust-gz.edu.cn).}%
}

\markboth{IEEE WIRELESS COMMUNICATIONS LETTERS,~Vol.~XX, No.~X, [Month]~[Year]}%
{Chen \MakeLowercase{\textit{et al.}}: SoM-Based Temporal-Adaptive Transmission for Perceptual Data Streams}

\maketitle

\begin{abstract}
Real-time perceptual data transmission over fluctuating wireless channels demands strict latency and reliability. Existing deep joint source-channel coding (JSCC) methods process frames in isolation, decoupling temporal source redundancy from channel dynamics. This paper proposes a source--channel coupled transmission framework that unifies both correlations into a single transmitter-side token allocation mechanism. Built on a state-space backbone, it employs a learnable predictor for temporal-adaptive token dropout, driven jointly by inter-frame motion from a temporal Mamba scan and predicted channel quality from causal channel state information. Experiments over time-correlated Rayleigh fading channels confirm genuine rate-distortion improvements, delivering superior reconstruction quality across diverse channel conditions without additional transmission overhead.
\end{abstract}


\section{Introduction}\label{sec:intro}

\IEEEPARstart{T}{he} advent of 6G interconnects massive intelligent agents---autonomous vehicles, robots, and industrial sensors---that continuously exchange high-dimensional perceptual data in real time for collaborative sensing and control~\cite{letaief2019roadmap}. These machine-oriented scenarios impose stringent latency and reliability requirements, since timely delivery of visual, thermal, or LiDAR streams directly affects downstream task safety. Transmitting such data over bandwidth-limited, time-varying wireless channels is fundamentally challenging: the traditional ``compress-then-transmit'' architecture, e.g., H.26x paired with LDPC, suffers from the cliff effect---reconstruction quality collapses below a channel threshold---and high cascading latency, both prohibitive for real-time streaming. Deep joint source-channel coding (JSCC) offers a compelling alternative, avoiding the cliff effect with graceful degradation.

Most JSCC work, however, remains confined to single-image transmission by processing each frame independently. Bourtsoulatze \textit{et al.}~\cite{bourtsoulatze2019deep} pioneered deep JSCC for wireless image transmission, and subsequent works extended it with attention~\cite{xu2021wireless}, channel adaptation~\cite{kurka2020deepjscc}, bandwidth-agile layered transmission~\cite{kurka2021bandwidth}, constellation-constrained coding~\cite{tung2022deepjscc}, nonlinear transform coding~\cite{dai2022nonlinear}, and online adaptation~\cite{dai2023adaptive}. The shift toward semantic and task-oriented communications~\cite{niu2022paradigm,dai2023beyondbits} further motivates goal-aware resource allocation. Guided by the Synesthesia of Machines (SoM) vision~\cite{cheng2023synesthesia}, recent studies proposed task-driven MIMO systems~\cite{li2025sommimo} and dynamic channel-adaptive schemes~\cite{li2026somdcat}. For continuous visual data, several works explored video transmission within JSCC or semantic communication frameworks~\cite{wang2022wireless,wang2023dvst,zhang2023edge,lu2022multimodal}. Yet most existing JSCC architectures inherit the single-image paradigm, processing frames independently and failing to exploit inter-frame temporal correlations; while video-oriented JSCC leverages temporal redundancy, it focuses on source compression and remains decoupled from temporal channel fading.

Extending to continuous streams introduces two coupled correlations that no prior video JSCC jointly exploits. First, consecutive frames exhibit strong source correlation, where a later frame is highly predictable from earlier ones; classical standards and recent video JSCC methods~\cite{wang2023dvst,zhang2023edge} exploit this redundancy purely to reduce transmitted data volume. Second, realistic mobile channels exhibit temporal correlation by evolving smoothly, rather than fluctuating independently as in block-fading models; conventional wireless systems address these dynamics purely at the physical layer, independently of semantic content. Crucially, these two dimensions are inherently coupled: source predictability determines how aggressively redundant representations can be compressed, while channel dynamics dictate how transmission resources should be allocated. To this end, we design a unified transmitter-side decision mechanism that conditions the adaptive transmission policy simultaneously on inter-frame motion and predicted channel quality, aligning with the SoM vision~\cite{cheng2023synesthesia} of integrating sensing, communication, and perception. The main contributions are summarized as follows.

\begin{itemize}
  \item \textbf{Framework level:} Continuous perceptual streams exhibit strong inter-frame source correlation, yet existing JSCC architectures process frames independently and decouple source redundancy from channel dynamics. This motivates a unified, transmitter-side allocation that jointly exploits both. To this end, we propose a reference/non-reference frame differentiated transmission framework, in which the reference frame is transmitted in full while non-reference frames undergo learnable, per-token dropout trained end-to-end via a straight-through estimator and a rate-distortion loss. This mechanism reduces non-reference-frame overhead by over 90\% without sacrificing reconstruction fidelity, and it establishes the overall architecture within which the following two algorithm-level modules operate.

  \item \textbf{Algorithm level (temporal modeling):} Within this framework, the dropout predictor must decide \emph{which} tokens to keep, but single-frame spatial features cannot capture motion continuity, leaving keep/drop decisions temporally blind. We therefore introduce a temporal Mamba scan into the predictor via spatio-temporal folding, treating the temporal dimension as the scan sequence, with a residual connection ensuring graceful degradation to the non-temporal baseline. This temporal awareness dramatically steepens the rate-distortion curve: the predictor reaches its peak plateau at only $\sim$3\% keep ratio, whereas the scan-free baseline requires 6\%--13\%, achieving strict Pareto dominance with higher PSNR at a lower rate.

  \item \textbf{Algorithm level (channel coupling):} Even with temporal awareness, the predictor remains blind to channel evolution, and under time-correlated fading the historical channel carries predictive value for the current one---yet receiver-side CSI arrives too late for transmitter-side decisions. To close this gap, we propose a causal delayed CSI injection that embeds the previously observed channel amplitude and noise level into the predictor, relying solely on historical, physically realizable information. This channel-aware conditioning yields consistent reconstruction quality gains while simultaneously reducing the transmitted data volume, confirming that the improvement stems from smarter resource allocation rather than increased bandwidth consumption.
\end{itemize}

The remainder of this paper is organized as follows. We establish the system model in Section~\ref{sec:system}. Section~\ref{sec:method} details the proposed method. Subsequently, extensive experimental results are discussed in Section~\ref{sec:experiments}. Finally, Section~\ref{sec:conclusion} concludes the paper.
\section{System Model}\label{sec:system}

\begin{figure}[t]
  \centering
  \includegraphics[width=0.95\columnwidth]{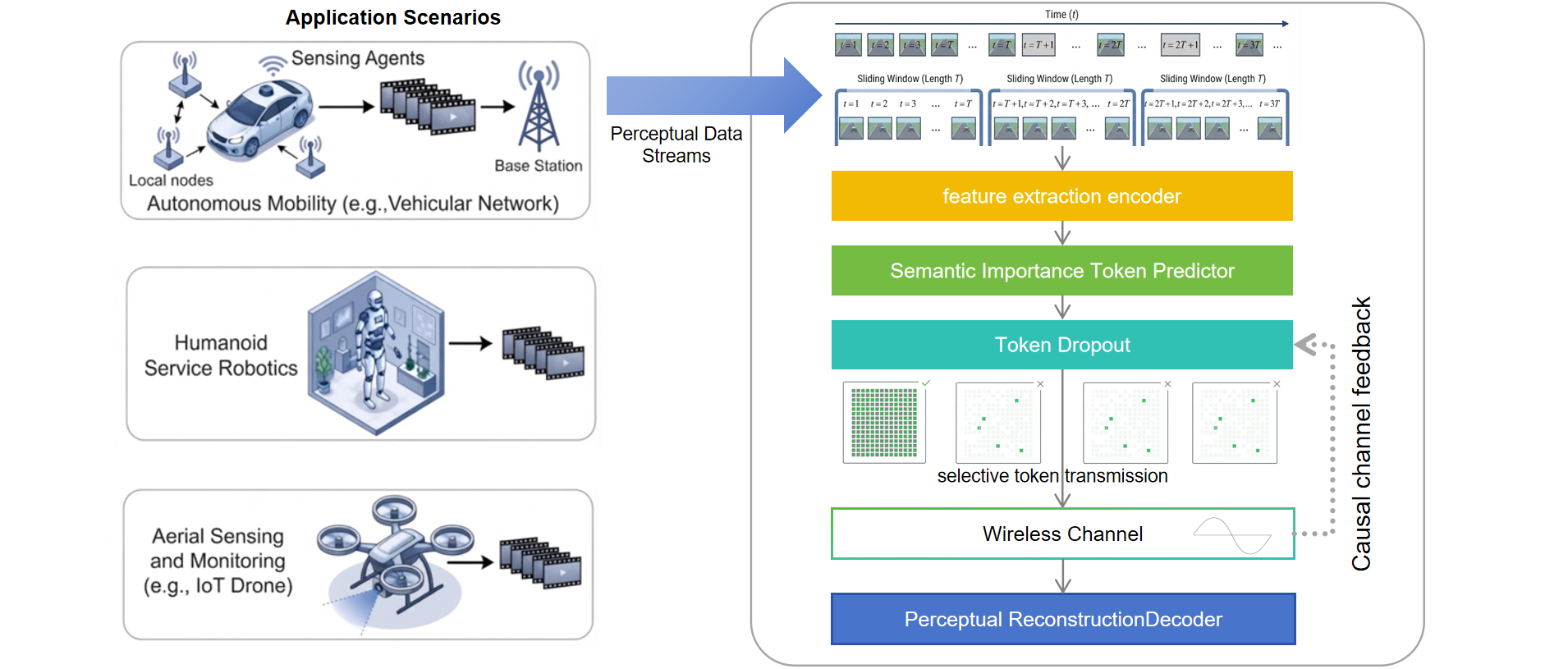}
  \caption{System architecture of the proposed framework.}
  \label{fig:architecture}
\end{figure}

We consider a continuous perceptual data stream produced by a sensing agent, such as a camera on a robot or vehicle. The stream is partitioned into contiguous windows of length $T$. Within each window, the initial frame is designated as the \emph{reference} frame and transmitted in full, while the subsequent $T-1$ frames are \emph{non-reference} frames subject to token dropout. The window length $T$ is a flexible runtime parameter: a smaller $T$ accommodates highly dynamic scenes or ultra-low latency, whereas a larger $T$ maximizes bandwidth efficiency for static content.The overall end-to-end transmission architecture is illustrated in Fig.~\ref{fig:architecture}.

\subsection{Encoding and Feature Representation}\label{sec:system:encode}

The V-Mamba encoder $f_{\text{enc}}$ maps each frame to a feature tensor:
\begin{equation}
  \zvec_t = f_{\text{enc}}(\xvec_t) \in \Real^{C \times h \times w},
  \label{eq:encoding}
\end{equation}
where $h \times w$ is the spatial resolution of the feature map and $C$ is the channel dimension. Each spatial position corresponds to a token, which is a $C$-dimensional vector, yielding $h \times w$ tokens per frame.

\subsection{Time-Correlated Rayleigh Fading Channel}\label{sec:system:channel}

Unlike the block fading assumption where channel coefficients are independent across frames, we model the time-correlated Rayleigh fading channel using a first-order autoregressive (AR(1)) process:
\begin{equation}
  h_t = \alpha \, h_{t-1} + \sqrt{1 - \alpha^2} \, n_t, \quad n_t \sim \mathcal{CN}(0, 1),
  \label{eq:ar1}
\end{equation}
where $\alpha \in [0, 1)$ is the temporal correlation coefficient---the larger $\alpha$, the more similar the channel coefficients of adjacent frames. For each arriving frame, the channel is characterized by a single scalar coefficient $h_t$, which remains constant within a frame duration consistent with the slow-fading assumption. The received signal at the receiver is:
\begin{equation}
  \yvec_t = h_t \, \tilde{\zvec}_t + \mathbf{n}_t,
  \label{eq:channel}
\end{equation}
where $\tilde{\zvec}_t$ is the (possibly token-dropped and power-normalized) transmitted feature and $\mathbf{n}_t$ is complex AWGN with total power $\sigma^2 = 1 / 10^{\text{SNR}/10}$ (i.e., $\mathbb{E}[|\mathbf{n}_t|^2] = \sigma^2$).

The receiver performs minimum mean square error (MMSE) equalization:
\begin{equation}
  \hat{\zvec}_t = \frac{h_t^* \, \yvec_t}{|h_t|^2 + \sigma^2}.
  \label{eq:mmse}
\end{equation}

This AR(1) model ($\alpha>0$) reflects the slow-fading regime, where adjacent frames share a similar channel and can be simultaneously hit by deep fading.

\section{Temporal-Adaptive Token Dropout via Spatio-Temporal Mamba}\label{sec:method}

\subsection{Reference/Non-Reference Frame Differentiated Transmission}\label{sec:method:dropout}

\begin{figure}[t]
  \centering
  \includegraphics[width=0.95\columnwidth]{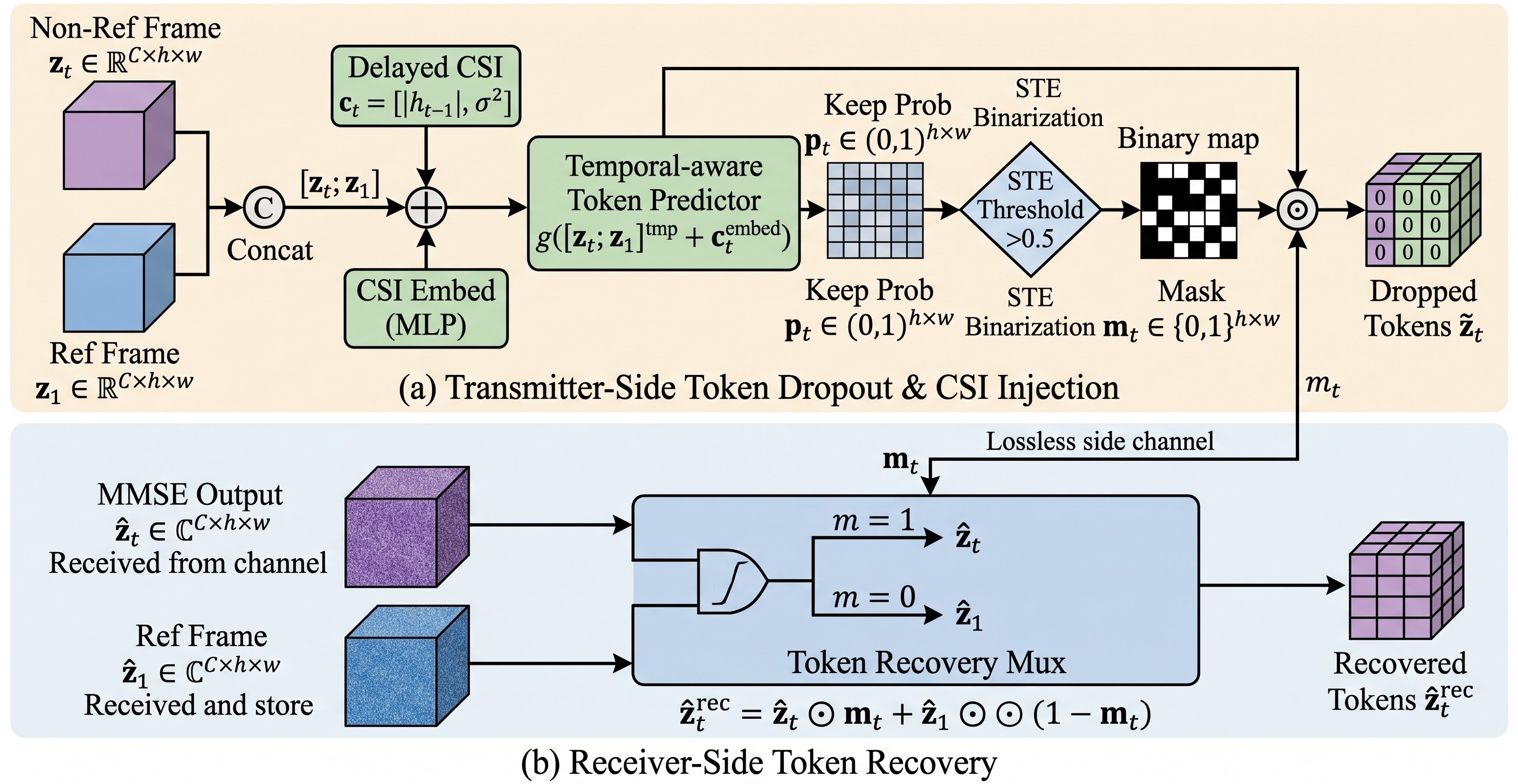}
  \caption{End-to-end workflow of selective token transmission and feature reconstruction.}
  \label{fig:token_dropout}
\end{figure}

The reference frame $\zvec_1$ is transmitted in full. For non-reference frames $\zvec_t$ ($t > 1$), only tokens that differ significantly from the reference frame are transmitted; the rest are dropped. At the receiver, dropped positions are filled with the corresponding tokens from the (received) reference frame. This transmit-drop / receiver-fill mechanism is illustrated in Fig.~\ref{fig:token_dropout}.

The dropout decision is made by a learnable token predictor $g$. For each non-reference frame, the reference frame features and the current frame features are concatenated along the channel dimension:
\begin{equation}
  [\zvec_1; \zvec_t] \in \Real^{2C \times h \times w},
  \label{eq:concat}
\end{equation}
and fed into a lightweight convolutional network consisting of $1\times1$ Conv $\rightarrow$ BN $\rightarrow$ GELU $\rightarrow$ depthwise separable $3\times3$ Conv $\rightarrow$ GELU $\rightarrow$ $1\times1$ Conv $\rightarrow$ Sigmoid. The predictor outputs a per-position keep probability:
\begin{equation}
  \pvec_t = g([\zvec_1; \zvec_t]) \in (0, 1)^{h \times w}.
  \label{eq:predictor}
\end{equation}

Since ``transmit/drop'' is a discrete decision that is non-differentiable, we employ the straight-through estimator (STE). In the forward pass, a hard threshold produces a binary mask:
\begin{equation}
  \mvec_t = \mathbb{1}[\pvec_t > 0.5],
  \label{eq:hard_mask}
\end{equation}
while in the backward pass, the gradient bypasses the threshold and flows directly to $\pvec_t$:
\begin{equation}
  \mvec_t^{\text{STE}} = \sd(\mvec_t) - \sd(\pvec_t) + \pvec_t,
  \label{eq:ste}
\end{equation}
where $\sd(\cdot)$ denotes stop-gradient. The transmitted feature is $\zvec_t \odot \mvec_t^{\text{STE}}$, and the reference frame mask is forced to all-ones.

\subsection{Joint Spatio-Temporal Mamba Scan}\label{sec:method:temporal}

To enable the token predictor to perceive inter-frame motion, we introduce a temporal Mamba scan before the dropout decision.

\begin{figure}[t]
  \centering
  \includegraphics[width=0.95\columnwidth]{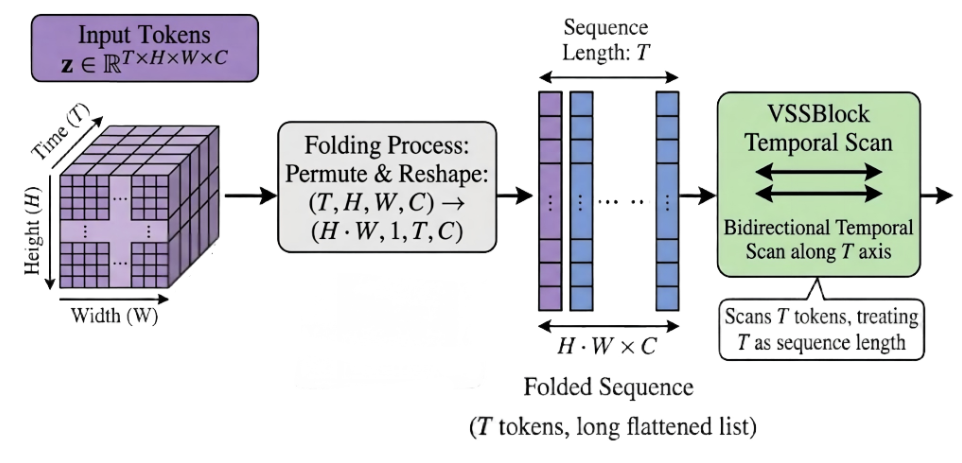}
  \caption{Spatio-temporal folding in the token predictor for motion modeling.}
  \label{fig:temporal_fold}
\end{figure}

The feature tensor $[\mathcal{B}, T, C, h, w]$ is reshaped via \textit{spatio-temporal folding}: we permute and reshape it into $[\mathcal{B} \cdot h \cdot w, 1, T, C]$, treating the temporal dimension $T$ as the sequence length. A Visual State Space Block (VSSBlock) with bidirectional scanning (forward + backward, \texttt{scan\_number=2}) is applied along this temporal sequence:
\begin{equation}
  \zvec^{\text{tmp}} = \text{Unfold}\!\Big(\text{VSSBlock}\big(\text{Fold}(\zvec)\big) + \text{Fold}(\zvec)\Big),
  \label{eq:temporal_mamba}
\end{equation}
where the residual connection ensures that the worst case degrades to the non-temporal baseline. The folded representation allows Mamba to scan along the time axis, which is equivalent to performing temporal modeling for each spatial position, thereby capturing object motion trends (Fig.~\ref{fig:temporal_fold}). The $\zvec$ in \eqref{eq:predictor} is then replaced by $\zvec^{\text{tmp}}$.

\subsection{Transmitter-Side CSI Injection}\label{sec:method:csi}

To ensure a strictly causal and physically realizable system, the transmitter relies solely on historical channel observations. Under AR(1) fading, $|h_{t-1}|$ predicts $|h_t|$ since $\mathbb{E}[h_t | h_{t-1}] = \alpha \, h_{t-1}$. As receiver-side CSI arrives too late for transmitter decisions, we inject causal CSI directly into the predictor. When transmitting frame $t$, the predictor combines the previously observed channel amplitude $|h_{t-1}|$, obtained via TDD reciprocity or a one-frame feedback delay, with the current noise level $\sigma^2$ to form a 2-dimensional vector:
\begin{equation}
  \mathbf{c}_t = \big[|h_{t-1}|,\; \sigma^2\big] \in \Real^2,
  \label{eq:csi_input}
\end{equation}
which is embedded via a two-layer MLP into a $C$-dimensional vector and broadcast-added to the temporal features:
\begin{equation}
  \zvec_t^{\text{csi}} = \zvec_t^{\text{tmp}} + \text{Embed}(|h_{t-1}|, \sigma^2).
  \label{eq:csi_inject}
\end{equation}

Consequently, the dropout predictor computes the keep probability as $\pvec_t = g([\zvec_1^{\text{tmp}};\, \zvec_t^{\text{csi}}])$.

This guides the predictor to make adaptive decisions: \textit{when the predicted channel is poor, retain more tokens; when the channel is good, drop more}. The scheme is \textbf{strictly causal}---the transmitter only uses historical, already-known channel states and does not depend on any future information.

\subsection{Rate-Distortion Joint Loss}\label{sec:method:loss}

To balance reconstruction quality (distortion $D$) and transmission overhead (rate $R$), we employ the rate-distortion joint loss:
\begin{equation}
  \mathcal{L} = D(\xvec, \hat{\xvec}) + \lambda \cdot R, \quad R = \frac{1}{T-1} \sum_{t>1} \mean(\mvec_t),
  \label{eq:rd_loss}
\end{equation}
where $R$ is the average retention ratio of non-reference frames (proportional to the number of transmitted tokens) and $\lambda$ is the rate-distortion weight. The $\lambda \cdot R$ term penalizes retention: a larger $\lambda$ forces more token dropping, yielding lower rate at slightly higher distortion. Sweeping $\lambda$ traces a family of rate-quality operating points.

\section{Experimental Results}\label{sec:experiments}

\subsection{Experimental Setup}\label{sec:exp:setup}

\textbf{Dataset.} We train on Robomind ($T = 4$ consecutive $256 \times 256$ frames, first as reference) and report main results on its test split. To examine cross-dataset behavior, we adopt UCF101 (human actions, larger inter-frame motion) as a held-out set, evaluating the Robomind-trained model directly without fine-tuning.

\textbf{Channel.} The channel is time-correlated Rayleigh fading with $\alpha = 0.9$ (AR(1) temporal correlation). The receiver performs MMSE equalization. Training SNR is randomly sampled from $[-5, -3, -1, 1, 3, 5, 7, 9, 11, 13]$\,dB per batch; test SNR values are $\{-5, 1, 7, 13\}$\,dB.

\textbf{Model.} The V-Mamba encoder/decoder uses EMBED\_DIM $= [128, 192, 256, 320]$, DEPTHS $= [2, 2, 6, 2]$, OUT\_CHANS $= 64$, SCAN\_NUMBER $= 2$, and Extent $=$ `MLP'. The token predictor includes a temporal VSSBlock and a CSI embedding module (2-layer MLP: $2 \rightarrow C/2 \rightarrow C$).

\textbf{Training.} The encoder and predictor share one AdamW optimizer (lr $= 10^{-4}$, weight decay $= 10^{-4}$); the decoder uses a separate AdamW. Cosine annealing with gradual warmup is applied. Training runs for 100 epochs with batch size 2. Gradient clipping at norm 1 is applied. Hardware: NVIDIA RTX 3090 24\,GB GPU.

\textbf{Evaluation metrics.} Peak signal-to-noise ratio (PSNR), non-reference frame retention ratio, and channel bandwidth ratio (CBR), defined as:
\begin{equation}
  \text{CBR} = \frac{N_{\text{feat}} \cdot (1 + (T-1) \cdot r_{\text{keep}}) / T}{N_{\text{pixel}} \cdot 2},
  \label{eq:cbr}
\end{equation}
where $r_{\text{keep}}$ is the average retention ratio of non-reference frames, $N_{\text{feat}}$ is the feature dimension, and $N_{\text{pixel}}$ is the input pixel count.

\subsection{Baseline Comparison: Full Transmission vs.\ Adaptive Transmission}\label{sec:exp:baseline}

Before analyzing individual components, we evaluate the overall performance of the proposed method against a naive full-transmission baseline. To ensure a strictly fair and rigorous comparison, the feature dimension of the baseline is fixed to 21, transmitting 100\% of tokens across all frames. In contrast, while our proposed scheme employs a raw feature dimension of $C=64$, it selectively transmits only critical tokens and aggressively compresses redundant representations. For instance, at the $\lambda=0.1$ operating point ($T=4$), the equivalent average transmitted dimension per frame is merely $\sim$18.8.\footnote{This equivalent dimension is calculated as $[64 \times 1 + (64 \times 0.058) \times 3]/4$, accounting for one reference frame transmitted in full and three non-reference frames with a 5.8\% token retention ratio.} Consequently, the full-transmission baseline consumes a strictly larger transmission bandwidth volume than our method across all test cases.

Table~\ref{tab:baseline_dropout} summarizes the reconstruction PSNR under time-correlated Rayleigh fading ($\alpha=0.9$). Even with a tighter effective bandwidth budget, the proposed scheme---integrating STE-guided selection, the temporal Mamba scan, and causal CSI---significantly outperforms the baseline, raising the PSNR to 30.33, 30.22, and 30.28\,dB at the $\lambda=10$, $\lambda=0.1$, and $\lambda=0.001$ operating points under $-5$\,dB SNR, respectively. Notably, this performance advantage becomes even more prominent under severe channel conditions, as evidenced by a $+5.53$\,dB gain at $-5$\,dB SNR compared to a $+2.22$\,dB gain at $13$\,dB SNR. This trend confirms that static full transmission suffers catastrophic degradation in deep fading, whereas our source--channel coupled allocation effectively safeguards critical semantic features. We adopt the high-compression point $\lambda=10$ and the low-compression point $\lambda=0.1$ as two representative operating points for all subsequent analyses.

\begin{table}[t]
  \centering
  \caption{PSNR (dB) of the proposed method vs.\ naive full transmission.}
  \label{tab:baseline_dropout}
  \begin{tabular}{lcccc}
    \toprule
    Method & $-5$\,dB & $1$\,dB & $7$\,dB & $13$\,dB \\
    \midrule
    Full transmission (dim=21, 100\%) & 24.80 & 27.68 & 30.39 & 32.36 \\
    \midrule
    \multicolumn{5}{l}{\textit{Proposed (STE + temporal Mamba scan + causal CSI)}} \\
    $\lambda=10$ ($\sim$97.0\% non-ref drop) & 30.33 & 32.92 & 34.15 & 34.58 \\
    $\lambda=0.1$ ($\sim$94.2\% non-ref drop) & 30.22 & 32.97 & 34.23 & 34.68 \\
    $\lambda=0.001$ ($\sim$95.0\% non-ref drop) & 30.28 & 32.94 & 34.20 & 34.64 \\
    \bottomrule
  \end{tabular}
\end{table}

\begin{figure*}[t]
  \centering
  \includegraphics[width=\textwidth]{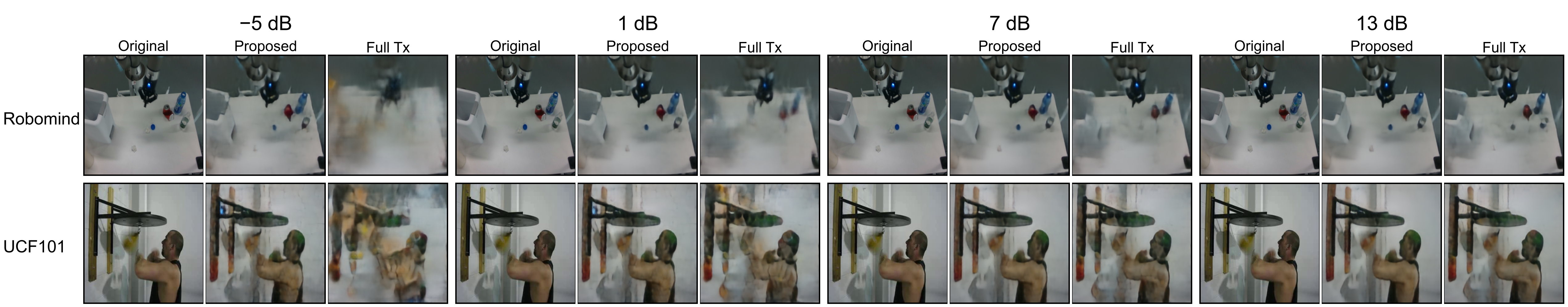}
  \caption{Visual reconstruction comparison between the proposed method and full transmission.}
  \label{fig:visual_comparison}
\end{figure*}

This quantitative superiority is clearly corroborated by the subjective reconstruction examples in Fig.~\ref{fig:visual_comparison}. Despite omitting over 94\% of non-reference tokens at $\lambda=0.1$, our scheme preserves sharp, high-fidelity semantic structures, whereas the full-transmission baseline suffers from severe noise contamination and spatial blurring under $-5$\,dB SNR.

\subsection{Cross-Dataset Validation on UCF101}\label{sec:exp:ucf101}

To confirm that the observed gains are not an artifact of overfitting to a specific dataset, we evaluate the zero-shot cross-dataset generalization capability of the proposed method. Specifically, we directly deploy the model trained on the Robomind dataset to evaluate the unseen UCF101 video sequences under the same time-correlated Rayleigh channel, without any fine-tuning.

Table~\ref{tab:ucf101} reports the generalization PSNR. To guarantee a fair comparison, the full-transmission baseline adopts a fixed feature dimension of 27. Following the same equivalent bandwidth logic, even at the highest-retention proposed operating point evaluated here at $\lambda=0.1$, which retains $22.9\%$ of non-reference tokens, our equivalent average transmitted dimension is strictly bounded at $\sim$27.0.\footnote{This equivalent dimension is calculated as $[64 \times 1 + (64 \times 0.229) \times 3]/4$, accounting for one reference frame transmitted in full and three non-reference frames with a 22.9\% token retention ratio.} Since the equivalent dimension is approximately 27.0, i.e., no more than 27, the baseline is allocated an equal or strictly larger transmission volume across all test cases.

Remarkably, despite this rigorous bandwidth constraint and the significant domain shift from Robomind to UCF101, the proposed method consistently and significantly surpasses the baseline across all SNR levels. For instance, our method achieves a PSNR of 17.05\,dB at $-5$\,dB SNR, providing a $+3.34$\,dB gain over the baseline. The best-performing point at $\lambda=0.1$, dropping 77.1\% of non-reference tokens, achieves a substantial PSNR gain of $+3.93$\,dB at $-5$\,dB SNR, jumping from 13.71\,dB to 17.64\,dB, and maintains a $+1.70$\,dB advantage even at $13$\,dB SNR. This robust cross-dataset performance confirms that the learned spatio-temporal Mamba scan and CSI-conditioned resource allocation effectively capture generalized inter-frame motion and channel dynamics, reliably translating to unseen visual domains.

\begin{table}[t]
  \centering
  \caption{PSNR (dB) on UCF101 vs.\ full transmission.}
  \label{tab:ucf101}
  \begin{tabular}{lcccc}
    \toprule
    Method & $-5$\,dB & $1$\,dB & $7$\,dB & $13$\,dB \\
    \midrule
    Full transmission (dim=27, 100\%) & 13.71 & 16.54 & 19.17 & 20.90 \\
    \midrule
    \multicolumn{5}{l}{\textit{Proposed (Zero-shot generalization on UCF101)}} \\
    $\lambda=10$  (82.6\% non-ref drop) & 17.05 & 19.76 & 21.42 & 22.23 \\
    $\lambda=0.1$ (77.1\% non-ref drop) & 17.64 & 20.26 & 21.85 & 22.60 \\
    $\lambda=0.001$ (77.8\% non-ref drop) & 17.16 & 19.96 & 21.61 & 22.48 \\
    \bottomrule
  \end{tabular}
\end{table}

\subsection{Ablation: Performance of CSI Injection}\label{sec:exp:csi}

Table~\ref{tab:csi_ablation} isolates the contribution of causal delayed CSI by comparing the full proposed method with and without CSI injection at the low-compression operating point ($\lambda=0.1$).

\begin{table}[t]
  \centering
  \caption{Ablation of causal CSI injection.}
  \label{tab:csi_ablation}
  \begin{tabular}{lccccc}
    \toprule
    Method & $-5$\,dB & $1$\,dB & $7$\,dB & $13$\,dB & Retention \\
    \midrule
    w/o causal CSI & 30.14 & 32.83 & 34.07 & 34.50 & $\sim$6.0\% \\
    Proposed (w/ CSI) & 30.22 & 32.97 & 34.23 & 34.68 & $\sim$5.8\% \\
    \textbf{Gain} & \textbf{+0.08} & \textbf{+0.14} & \textbf{+0.16} & \textbf{+0.18} & --- \\
    \bottomrule
  \end{tabular}
\end{table}

Causal CSI yields consistent gains of $+0.08$ to $+0.18$\,dB while \textit{reducing} the retention ratio from $\sim$6.0\% to $\sim$5.8\%, confirming that the boost stems from channel-aware allocation rather than more bandwidth. The modest gain is expected, as the predictive power of $|h_{t-1}|$ is bounded by $\alpha=0.9$ under a per-frame scalar channel. The scheme remains strictly causal, relying solely on $|h_{t-1}|$ via TDD reciprocity or one-frame feedback, and the improved PSNR coincides with a \textit{lower} retention ratio, confirming that the predictor preserves critical tokens during deep fades while dropping redundant ones under favorable conditions.

\subsection{Ablation: Temporal Interaction Module}\label{sec:exp:temporal_ablation}

\begin{figure}[t]
  \centering
  \includegraphics[width=\columnwidth]{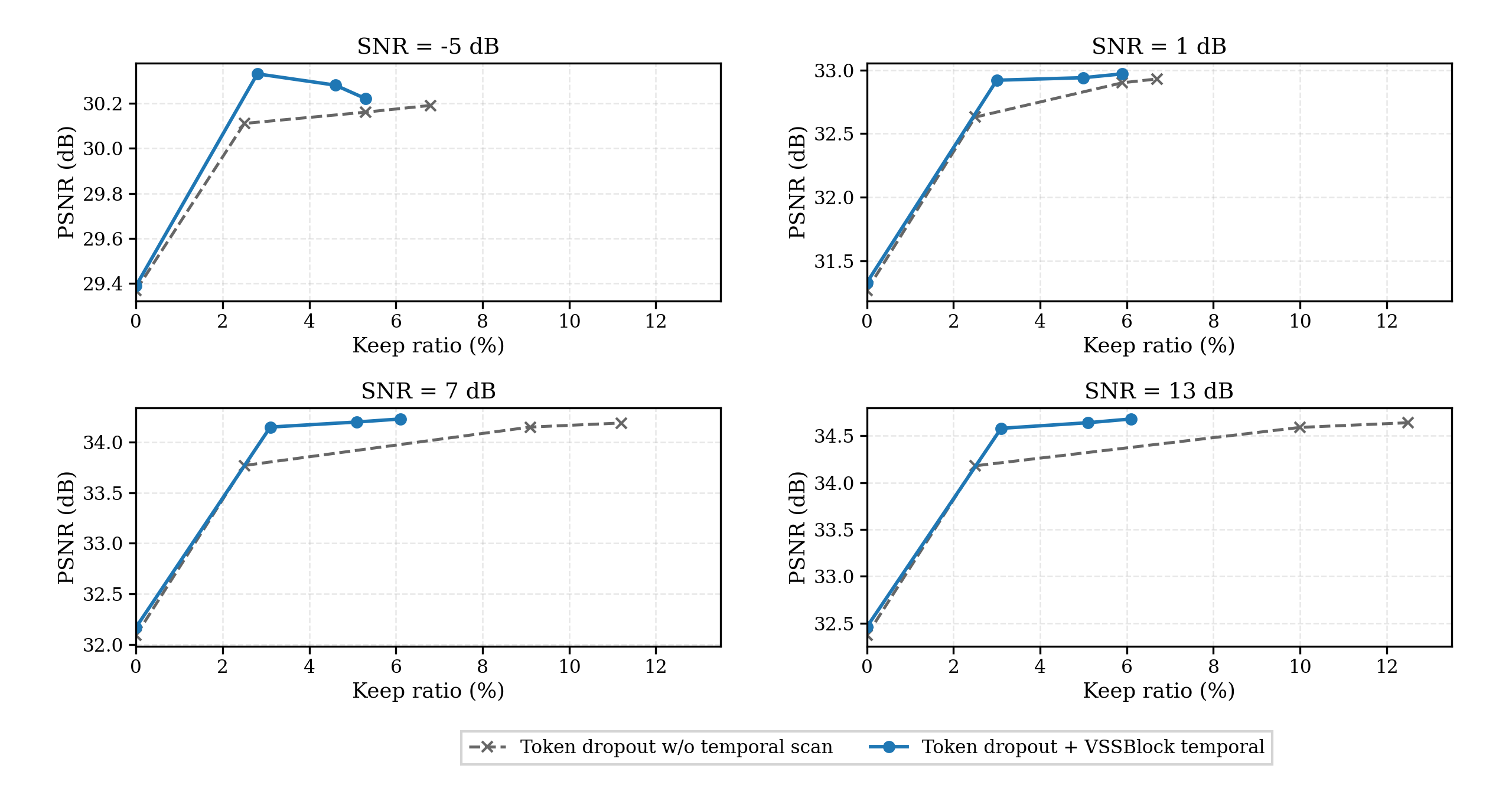}
  \caption{Ablation study of the temporal Mamba scan on rate-distortion (R-D) performance.}
  \label{fig:temporal_ablation}
\end{figure}

To isolate the contribution of the temporal Mamba scan, Fig.~\ref{fig:temporal_ablation} compares the rate-distortion (R-D) operating curves of adaptive token dropout \textit{with} and \textit{without} the temporal scan across four SNR levels. The X-axis highlights the ultra-high compression regime where the keep ratio is $\le 13.5\%$.

A direct visual analysis of Fig.~\ref{fig:temporal_ablation} reveals the striking advantage introduced by the temporal interaction: the temporal Mamba scan dramatically steepens the R-D curve. While the scan-free baseline, represented by the dashed gray line, requires a $6\%$ to $13\%$ keep ratio to reach its peak fidelity depending on the SNR, the proposed temporal-equipped predictor, indicated by the solid blue line, sharply converges to its peak plateau at merely $\sim$3\%. Crucially, the proposed method demonstrates strict Pareto dominance: it achieves a \textit{higher} maximum PSNR while dropping \textit{more} tokens than the baseline's best point. By effectively capturing inter-frame motion predictability, the temporal module significantly slashes transmission overhead and actively elevates the reconstruction upper bound.
\section{Conclusion}\label{sec:conclusion}

This paper proposed a temporal-adaptive transmission framework for perceptual data streams over time-correlated fading channels. We developed a reference/non-reference differentiated transmission mechanism where a learnable predictor, trained via STE and a rate-distortion loss, reduces non-reference transmission overhead by over 90\%. This adaptive transmission strategy is jointly driven by a temporal Mamba scan utilizing spatio-temporal folding for motion awareness, and causal transmitter-side CSI injection to shape resource allocation prior to transmission. Experiments under time-correlated Rayleigh fading confirm consistent rate-distortion improvements stemming from intelligent channel-adaptive allocation rather than increased bandwidth. Future work will explore multi-layer CSI, stronger temporal modeling, and comparisons with separation-based standard video coding baselines, extending this semantics-aware framework to 6G goal-oriented communications.


\end{document}